\documentclass[journal]{IEEEtran}
\usepackage{amsmath,amssymb,amsthm,booktabs,cite,enumitem,microtype}
\usepackage{xcolor}
\usepackage[hidelinks]{hyperref}
\hypersetup{
  pdftitle={Information-Theoretic Optimality of Cascade Codes for k=4},
  pdfauthor={Soheil Mohajer}
}

\usepackage{amsmath}

\providecommand{\modelsubsec}[1]{\hyperref[sec:#1]{Section~\ref*{sec:model}-\ref*{sec:#1}}}

\providecommand{\IT}{\mathcal R_{\mathrm{IT}}}
\providecommand{\subt}[1]{\par\smallskip\noindent\textit{#1.}\enspace}
\providecommand{\eqn}[1]{\eqref{eq:#1}}
\providecommand{\nchoosek}[2]{\binom{#1}{#2}}

\newcounter{stepcounter}
\renewcommand{\thestepcounter}{(\alph{stepcounter})}
\makeatletter
\newcommand{\stepeq}[2]{%
    \ifmeasuring@
    \else
        \refstepcounter{stepcounter}%
        \ltx@label{#1}%
    \fi
    \overset{\text{\thestepcounter}}{#2}%
}
\makeatother

\newcommand{\cntsymb}{h}
\newcounter{hcount}

\newcommand{\newh}[1]{%
  \stepcounter{hcount}%
  \expandafter\xdef\csname h#1\endcsname{\thehcount}%
}

\newcommand{\cnt}[1]{%
  \cntsymb_{\csname h#1\endcsname}%
}

\newcommand{\Rcc}{\mathcal{R}_{\mathrm{cascade}}}

\newtheorem{theorem}{Theorem}
\newtheorem{lemma}{Lemma}

\title{Information-Theoretic Optimality of Cascade Codes for $k=4$}
\author{Soheil Mohajer\\[0.4em]
  {\normalsize Department of Electrical and Computer Engineering}\\
  {\normalsize University of Minnesota, Minneapolis, MN 55455, USA}\\
  {\normalsize\href{mailto:soheil@umn.edu}{soheil@umn.edu}}}

\begin{document}
\maketitle

\begin{abstract}
We characterize the storage--bandwidth trade-off for exact-repair regenerating codes with reconstruction degree $k=4$ and every repair degree $4\le d<n$. Space sharing among the four cascade modes attains the entire boundary. The functional-repair cut-set bound gives the two endpoint bounds and the segment adjacent to minimum storage. We prove the other two supporting inequalities by sequential recovery and conditional sampling, respectively. The second proof bounds the information shared by two repair messages from the same helper and applies uniformly in $d$.
\end{abstract}


\section{Introduction}
A regenerating code stores a file across $n$ nodes so that any $k$ nodes recover it. A replacement node contacts $d$ surviving nodes and downloads a message from each. Functional repair allows new contents provided the system retains its recovery and repair guarantees. Exact repair requires the replacement to reproduce the failed node's contents. This distinction changes the storage--bandwidth trade-off even for four nodes \cite{DGWWR10,Wu10,Tian14}.

Cascade codes provide $k$ operating points for every $n>d\ge k$. Elyasi and Mohajer conjectured that space sharing among these points attains the exact-repair trade-off \cite[Sec.~IX]{EM20cascade}. The two extreme points minimize repair bandwidth and storage, respectively. The construction attains the cut-set bound at the corner next to minimum storage. The main converse question is which lines joining consecutive corners support the entire achievable region.

For $k=4$, the cut-set bound leaves two segments to establish. Both depend on how much information a helper can reuse when it participates in different repairs. For the segment joining modes $1$ and $2$, we recover the file in two orders and combine the resulting entropy bounds. For the segment joining modes $2$ and $3$, we adapt Tian's conditional-copy argument \cite[Sec.~4.2]{Tian26b}. We draw a conditional copy of three stored variables for each helper. These copies let us relate the messages used to repair a node to the messages that the same node sends when it acts as a helper.

\subsection{Prior work}

\subt{Functional repair and the two extreme points}
Dimakis et al.\ \cite{DGWWR10} modeled successive failures and repairs by an information-flow graph. A cut separating the file from a data collector bounds the information that each of the $k$ recovered nodes can contribute. Under functional repair, this bound is attainable \cite{Wu10}. Surveys of the resulting coding problems appear in \cite{DimakisSurvey11,BalajiEtAl23}.

At minimum bandwidth, a replacement node can use its entire download as stored data. At minimum storage, any $k$ nodes together have just enough storage to hold the file. These two constraints led to different exact-repair constructions. Early work treated minimum bandwidth \cite{rashmiSubspace} and used interference alignment to reduce downloads at minimum storage \cite{SuhRam11,shahIA,Cadambe13}. Rashmi, Shah, and Kumar \cite{RSK11} gave product-matrix codes for the minimum-bandwidth point for all admissible parameters and the minimum-storage point for $d\ge 2k-2$. Ye and Barg \cite{YeBarg17} constructed high-rate array codes with optimal repair bandwidth.

\subt{Interior points and the development of cascade codes}
The difficulty in the interior is that a helper stores one variable but must generate messages for several possible failures. Shah et al.\ \cite{SRKR12} used this dependence to exclude interior points of the functional-repair curve outside a neighborhood of minimum storage. Sasidharan, Senthoor, and Kumar \cite{SSK14} strengthened the converse to rule out even asymptotic attainment of parts of that curve. Duursma derived two complementary outer bounds \cite{Duu14} and later obtained bounds in terms of shortened codes \cite{Duu15}. Sasidharan et al.\ \cite{SSK16} organized the repair messages into a matrix to bound their joint entropy. For $k=3$ and $n=d+1$, the repair-matrix bound and improved layered codes give the full trade-off \cite{SSK15,SSK16}. Restriction to $d+1$ nodes gives the same converse for larger $n$, and cascade codes attain the corresponding corners \cite{EM20cascade}.

On the construction side, Goparaju et al.\ \cite{GEC14} developed inner bounds, and Tian et al.\ \cite{TSAVK15} combined small error-correcting codes according to block designs to obtain layered codes. Elyasi, Mohajer, and Tandon \cite{EMT15} derived bounds for linear codes with $n=k+1$ and $d=k$. For $n>k$ and $d=k$, Elyasi and Mohajer used a probabilistic existence argument for part of the trade-off \cite{EM15} and developed explicit determinant codes \cite{EM16isit,EM16}. A subsequent formulation made the message from each helper independent of the identities of the other helpers and treated multiple failures \cite{EM19}.

Elyasi and Mohajer extended determinant coding to general repair degrees over a range of small repair bandwidths \cite{EM17icc} and constructed $k$ operating points for $k=d-1$ \cite{EM17all}. The cascade construction \cite{EM18isit,EM20cascade} couples determinant codes of different modes so that symbols needed for recovery in one component can be supplied by another. For $k=4$, the four resulting operating points leave three lines to check. The cut-set bound supports the line between modes $3$ and $4$ for every $d$.

\subt{Entropy converses and conditional copies}
Tian's characterization of $(4,3,3)$ \cite{Tian14} showed how symmetry and computer-aided entropy inequalities can yield a sharp converse beyond the cut-set bound. Restricting a code to five nodes extends his $(5,4,4)$ converse \cite{Tian15} to every $n>4$ with $k=d=4$. Tian et al.\ \cite{TPHZ21} developed computational methods for entropy-based linear programs. Chen and Tian \cite{CT22} used a reduced optimization problem to tighten the outer bound for $(6,5,5)$. Tian later obtained the regions for $(6,5,5)$ and $(7,6,6)$ \cite{Tian26a} and proved a converse for all $d=k$ \cite{Tian26b}, establishing the optimality of layered codes for $n=k+1$ and determinant codes for arbitrary $n>k$.

The proof of \eqn{second} owes its central construction to Tian \cite[Sec.~4.2, Lemma~2]{Tian26b}. In his proof, different senders have different tuples of stored variables as side information. Collecting the original tuples can reveal the entire file. Tian instead samples a copy of each tuple conditional on its sender's contents. Each sender and its copy retain the required joint distribution, while the sampling rule controls how much the copies collectively reveal. Tian uses this control in an induction over the segments of the trade-off. In Section~\ref{app:it}, each of the $d-3$ helpers copies the same triple of stored variables using its own conditional distribution. We bound the additional information these copies reveal after observing the messages for each of two repairs. This yields the middle inequality for $d>4$.

\section{Model and preliminaries}\label{sec:model}
\subsection{Exact repair}
Fix $n>d\ge k=4$ and set $s=d-k+1=d-3$. Write $[n]=\{1,\ldots,n\}$ and $[a:b]=\{a,a+1,\ldots,b\}$ for integers $a\le b$, with $[a:b]=\varnothing$ if $a>b$.

Let $M$ be a file of entropy $F=H(M)>0$. We measure entropy in base $q$, where $q$ is the size of the alphabet $\mathbb F_q$. Node $i\in[n]$ stores $W_i$, and we write $W_A=(W_i:i\in A)$. The encoder and the storage budget satisfy
\[
 H(W_i\mid M)=0,\qquad H(W_i)\le\alpha.
\]
An exact-repair regenerating code must satisfy two requirements.
\begin{enumerate}
\item \textbf{Data recovery.} Any $k$ nodes determine the file. For every $A\subseteq[n]$ with $|A|=k$,
\[
 H(M\mid W_A)=0.
\]
\item \textbf{Exact repair.} For every failed node $f$ and every helper set $D\subseteq[n]\setminus\{f\}$ of size $d$, each $j\in D$ sends a message $S_{j\to f}^{D}$ satisfying
\[
 H(S_{j\to f}^{D}\mid W_j)=0,\qquad H(S_{j\to f}^{D})\le\beta.
\]
The messages must reproduce the original contents of node $f$, so
\[
 H(W_f\mid(S_{j\to f}^{D}:j\in D))=0.
\]
The total repair bandwidth budget is $d\beta$.
\end{enumerate}

\subsection{Cascade codes and supporting lines}\label{sec:cascade}
Let $\IT$ be the closure of all achievable pairs $(\alpha/F,\beta/F)$ under exact repair. For each mode $\mu\in[4]$, the cascade construction \cite[Theorem~1]{EM20cascade} achieves
\begin{equation}\label{eq:modes}
\begin{aligned}
 \alpha_\mu&=\sum_{j=0}^{\mu}(s-1)^{\mu-j}\binom{k}{j},\\
 \beta_\mu&=\sum_{j=1}^{\mu}(s-1)^{\mu-j}\binom{k-1}{j-1},\\
 F_\mu&=k\alpha_\mu-\binom{k}{\mu+1},
\end{aligned}
\end{equation}
where $0^0=1$ and $\nchoosek{a}{b}=0$ for $b\notin[0:a]$. Substitution gives
\begin{equation}\label{eq:vertices}
\begin{array}{c|ccc}
 \mu&\alpha_\mu&\beta_\mu&F_\mu\\ \hline
 1&d&1&4d-6\\
 2&s(s+2)+3&s+2&4\alpha_2-4\\
 3&s(1+s+s^2)+1&1+s+s^2&4\alpha_3-1\\
 4&s^4&s^3&4\alpha_4 .
\end{array}
\end{equation}
Mode $1$ minimizes repair bandwidth (MBR), and mode $4$ minimizes storage (MSR). By splitting the file into independent parts and encoding each part separately, we obtain convex combinations of the normalized mode points with weights given by the file fractions. Let $\Rcc$ denote the closure of the resulting region, including all pairs obtained by allowing unused storage or bandwidth.

\subsection{Restriction and symmetry}\label{sec:sym}
The cascade code parameters in~\eqref{eq:modes} do not depend on $n$. This suggests that the optimum trade-off may not depend on $n$. To show optimality, we restrict the code to any $d+1$ nodes. Any such subset of an $(n,k,d)$ exact-repair regenerating code forms a $(d+1,k,d)$ code. Thus, any bound for $n=d+1$ nodes is a valid bound for an arbitrary $n$-node code. In the restricted code, the only possible helper set for the repair of node $f$ is $D=[d+1]\setminus\{f\}$, so we can omit $D$ from $S_{j\to f}^D$. For disjoint sets $A$ and $J$, let $S_{A\to J}$ collect all repair messages from $A$ to $J$. We omit braces when $A$ or $J$ is a singleton. A tuple with no messages is constant.

Stacking independent copies over all node permutations yields a symmetric code \cite{Tian14}. Each joint entropy is then invariant under simultaneous relabeling of all its indices. Dividing by the number of copies gives the mean of the corresponding original entropies. We use this normalization for symmetric averages.

\section{The exact-repair trade-off}\label{sec:main}
The four cascade modes in \eqn{vertices} give an achievable region by space sharing \cite{EM18isit,EM20cascade}. We show that three supporting lines and the two endpoint bounds characterize this region exactly.

\begin{theorem}\label{th:cascade}
For every $n>d\ge4$, the exact-repair region satisfies $\IT=\Rcc$. Specifically, for $F>0$, a pair $(\alpha/F,\beta/F)$ belongs to this region if and only if
\begin{subequations}\label{eq:tradeoff}
\begin{align}
 F&\le (4d-6)\beta, \label{eq:mbr}\\
 3(d-2)F&\le 2(3d-7)\alpha \notag\\
 &\quad +2(3d^2-14d+18)\beta, \label{eq:first}\\
 (3d^2-16d+22)F&\le (8d^2-43d+59)\alpha \notag\\
 &\quad +(4d^3-33d^2+92d-86)\beta, \label{eq:second}\\
 F&\le 3\alpha+(d-3)\beta, \label{eq:third}\\
 F&\le 4\alpha. \label{eq:msr}
\end{align}
\end{subequations}
\end{theorem}

\begin{proof}
In the $(\alpha/F,\beta/F)$ plane, consecutive supporting lines in \eqn{mbr}--\eqn{msr} intersect at the four normalized cascade points $(\alpha_\mu/F_\mu,\beta_\mu/F_\mu)$ from \eqn{vertices}, in order of increasing mode $\mu$. The cascade construction \cite{EM20cascade} achieves these points. Space sharing and unused resources yield the entire region in the closure. It remains to prove the converse.

Every exact-repair code also satisfies the requirements of functional repair. The cut-set bound~\cite{DGWWR10} therefore gives
\begin{equation}\label{eq:cut}
 F\le\sum_{j=0}^{3}\min\{\alpha,(d-j)\beta\}.
\end{equation}
Bounding all four summands by $(d-j)\beta$ gives \eqn{mbr}, since $\sum_{j=0}^{3}(d-j)=4d-6$. Bounding all four by $\alpha$ gives \eqn{msr}. Taking $\alpha$ for $j=0,1,2$ and $(d-3)\beta$ for $j=3$ gives \eqn{third}.

Two inequalities remain. Section~\ref{app:first-facet} proves \eqn{first} by combining two bounds on $F$ obtained from different orders of recovery. Section~\ref{app:it} adapts Tian's conditional-copy argument \cite[Sec.~4.2]{Tian26b} to prove \eqn{second} for all $d\ge4$.
\end{proof}

\section{Optimality of the facet between modes 1 and 2: Sequential recovery}\label{app:first-facet}
We distinguish five nodes and group the remaining $t=d-4$ helpers. The following lemma lets the second stage of a recovery procedure use information revealed in the first stage.

\begin{lemma}\label{lem:sequential}
Let $(A,B,K,L_1,L_2,X)$ be a tuple of random variables with $H(L_1\mid K)=0$, $H(L_2\mid K,A)=0$, and $H(X\mid K,A,B)=0$. Then we have
\begin{equation}\label{eq:sequential}
 H(X\mid K)\le H(A\mid L_1)+H(B\mid L_2).
\end{equation}
\end{lemma}
\begin{proof}[Proof of Lemma~\ref{lem:sequential}]
By the chain rule,
\setcounter{stepcounter}{8}
\def\theHstepcounter{seq.lemma.\arabic{stepcounter}}
\[
\begin{aligned}
 H(X\mid K)&\le H(X,A,B\mid K)\\
 &=H(A,B\mid K)+H(X\mid K,A,B)\\
 &\stepeq{step:seq:lemma:i}{=}H(A,B\mid K)\\
 &\stepeq{step:seq:lemma:j}{=}H(A\mid K)+H(B\mid K,A)\\
 &\stepeq{step:seq:lemma:k}{=}H(A\mid K,L_1)+H(B\mid K,A,L_2)\\
 &\stepeq{step:seq:lemma:l}{\le}H(A\mid L_1)+H(B\mid L_2).
\end{aligned}
\]
In step~\ref{step:seq:lemma:i}, we use the fact that $H(X\mid A,B,K)=0$. Step~\ref{step:seq:lemma:j} follows from the chain rule, and~\ref{step:seq:lemma:k} holds since $L_1$ is a function of $K$ and $L_2$ is a function of $(K,A)$. In~\ref{step:seq:lemma:l} we use the fact that conditioning cannot increase entropy.
\end{proof}

\begin{proof}[Proof of \eqn{first}]
As discussed in Section~\ref{sec:sym}, we may restrict to $n=d+1$ and assume symmetry. Puncturing preserves $(\alpha,\beta,F)$, and symmetrization multiplies all three parameters by the same factor. Our first estimate, \eqn{first-estimate}, subtracts two entropies for a single helper. The second, \eqn{second-estimate}, adds the corresponding entropies for the group of $t$ additional helpers. Subadditivity lets us cancel these terms by weighting the first estimate by $3t$.

Table~\ref{tab:entropy} lists the entropies used in both converse sections. By symmetry, each entry represents all simultaneous permutations of its node indices. Set $Y=[6:d+1]$ and $t=|Y|=d-4$. Define
\begin{equation}\label{eq:de:vars}
\begin{alignedat}{3}
 U&=S_{5\to2},&\qquad V&=S_{3\to2},&\qquad R&=S_{3\to5},\\
 P&=S_{4\to2},& Q&=S_{4\to3},& T&=S_{5\to4},\\
 Z_i&=S_{Y\to i},& i&=2,3.
\end{alignedat}
\end{equation}
When $t=0$, both $Z_2$ and $Z_3$ are constant.

\begin{table}[t]
\centering\small
\caption{List of variables and entropies}
\label{tab:entropy}
\renewcommand{\arraystretch}{1.06}
\setcounter{hcount}{0}
\newcommand{\entropyrow}[2]{\newh{#1}$\cnt{#1}$ & $#2$\\}
\begin{tabular}{@{}cl@{}}
\toprule
Short symbol & Quantity\\ \midrule
\entropyrow{w}{H(W_1)}
\entropyrow{s}{H(S_{1\to2})}
\entropyrow{ww}{H(W_1,W_2)}
\entropyrow{sot}{H(S_{1\to2},S_{1\to3})}
\entropyrow{sto}{H(S_{1\to3},S_{2\to3})}
\addlinespace[2pt]
\entropyrow{sao}{H(S_{Y\to2})}
\entropyrow{sat}{H(S_{Y\to1},S_{Y\to2})}
\addlinespace[2pt]
\entropyrow{wwsxo}{H(W_1,W_2,S_{3\to2})}
\entropyrow{wwsxy}{H(W_1,W_2,S_{3\to4})}
\entropyrow{wwsax}{H(W_1,W_2,S_{Y\to3})}
\addlinespace[2pt]
\entropyrow{wwsto}{H(W_1,W_2,S_{3\to2},S_{4\to2})}
\entropyrow{wwsxosxy}{H(W_1,W_2,S_{4\to2},S_{4\to3})}
\entropyrow{wwsxosyx}{H(W_1,W_2,S_{3\to4},S_{4\to2})}
\entropyrow{wwsxosyt}{H(W_1,W_2,S_{3\to1},S_{4\to2})}
\entropyrow{wwsxosax}{H(W_2,W_5,S_{3\to5},S_{Y\to3})}
\entropyrow{wwwsxo}{H(W_1,W_2,W_5,S_{3\to5})}
\addlinespace[2pt]
\entropyrow{wsxyszyzuysay}{H(W_1,S_{3\to2},S_{4\to2},S_{5\to2},S_{Y\to2})}
\entropyrow{wwsxosxtsyo}{H(W_2,W_5,S_{3\to2},S_{4\to2},S_{3\to5})}
\entropyrow{wwsxosyosax}{H(W_2,W_5,S_{3\to2},S_{4\to2},S_{Y\to3})}
\entropyrow{wwwsxosot}{H(W_1,W_2,W_5,S_{3\to5},S_{5\to2})}
\addlinespace[2pt]
\entropyrow{wwsxosxyszysay}{H(W_1,W_5,S_{4\to2},S_{3\to2},S_{3\to5},S_{Y\to2})}
\entropyrow{wwsxosyxsyzszxsaz}{H(W_1,W_5,S_{3\to2},S_{4\to2},S_{4\to3},S_{3\to5},S_{Y\to2})}
\addlinespace[2pt]
\entropyrow{sxyIwwzyo}{H(S_{4\to3}\mid W_1,W_2,S_{3\to2})}
\entropyrow{saxIwwsxo}{H(S_{Y\to3}\mid W_1,W_2,S_{3\to2})}
\bottomrule
\end{tabular}
\end{table}

The repair message $U$ is determined by $W_5$, and $(V,R)$ is a function of $W_3$. Moreover, by the exact repair property, $W_2$ can be repaired by the helper set $\{1,3,4,5\}\cup Y$. Similarly, $W_3$ can be repaired from the helper set $\{1,2,4,5\}\cup Y$. That is,
\begin{align}
 &H(W_2\mid W_1,U,V,P,Z_2)\notag\\
 &\qquad=H(W_2\mid W_1,W_5,V,P,Z_2)\notag\\
 &\qquad=H(W_2\mid W_1,W_3,U,P,Z_2)\notag\\
 &\qquad=H(W_2\mid W_1,W_3,W_5,P,Z_2)=0,\label{eq:repair-two}\\
 &H(W_3\mid W_1,W_2,W_5,Q,Z_3)=0.\label{eq:repair-three}
\end{align}
The contents of any four nodes determine the file. Every stored variable and repair message is determined by the file.

\subt{Bounds used in both estimates}
We start with
\[
\setcounter{stepcounter}{0}
\def\theHstepcounter{seq.common.\arabic{stepcounter}}
\begin{aligned}
 H(W_1,W_2,V,U)-H(U)&=H(W_1,W_2,V\mid U)\\
 &\stepeq{step:seq:common:a}{\le}H(V)+H(W_1,P,Z_2\mid U,V)\\
 &=H(V)+H(W_1,U,V,P,Z_2)\\
 &\quad-H(U,V).
\end{aligned}
\]
Note that~\ref{step:seq:common:a} follows from Lemma~\ref{lem:sequential} with
\[
\begin{alignedat}{3}
 A&=V,&\quad B&=(W_1,P,Z_2),&\quad K&=U,\\
 L_1&=\varnothing,& L_2&=(U,V),& X&=(W_1,W_2,V).
\end{alignedat}
\]
Indeed, $K$ and $A$ determine $L_2$, and $K,A,B$ supply all the inputs to \eqn{repair-two}. By symmetry, exchanging helpers $4$ and $5$ identifies $H(W_1,W_2,V,U)$ with $\cnt{wwsto}$. Thus
\begin{equation}\label{eq:h9-bound}
 \cnt{wwsto}\le 2\cnt{s}+\cnt{wsxyszyzuysay}-\cnt{sto}.
\end{equation}
Consequently,
\begin{equation}\label{eq:budget-pair}
\begin{split}
 H(W_1,W_2,V,U)&\le H(U)+H(V)+H(W_1)+H(U,V)\\
 &\quad+H(P)+H(Z_2)-H(U,V)\\
 &\stepeq{step:seq:common:b}{=}3\cnt{s}+\cnt{w}+\cnt{sao},
\end{split}
\end{equation}
where~\ref{step:seq:common:b} holds by symmetry, since $H(P)=H(V)=H(U)=\cnt{s}$.

We also have
\begin{align}
 &H(W_2,W_3,W_5,P)\stepeq{step:seq:common:c}{=}H(W_2,W_3,W_5,P,V,R)\notag\\
 &\quad=H(V,R)+H(W_2,W_3,W_5,P\mid V,R)\notag\\
 &\quad\le H(V,R)+H(W_3\mid V,R)+H(W_2,W_5,P\mid V,R)\notag\\
 &\quad=H(W_3,V,R)+H(W_2,W_5,P,V,R)-H(V,R)\notag\\
 &\quad\stepeq{step:seq:common:d}{=}H(W_3)+H(W_2,W_5,P,V,R)-H(V,R).
 \label{eq:node-three}
\end{align}
Here, steps~\ref{step:seq:common:c} and~\ref{step:seq:common:d} hold since $W_3$ determines $(V,R)$. This can be rewritten as
\begin{equation}\label{eq:h14-bound}
 \cnt{wwwsxo}\le \cnt{w}+\cnt{wwsxosxtsyo}-\cnt{sot}.
\end{equation}

Next, we apply Lemma~\ref{lem:sequential} with
\[
\begin{alignedat}{3}
 A&=(W_1,W_3,Z_2),&\quad B&=W_5,&\quad K&=(U,P),\\
 L_1&=\varnothing,& L_2&=(W_1,W_2,U,R),& X&=M.
\end{alignedat}
\]
Here $K$ and $A$ determine $W_2$ by \eqn{repair-two} and $R$ from $W_3$, so they determine $L_2$. Adding $B$ gives the contents of four nodes. In particular,
\begin{align}
 &H(X\mid K,A,B)=H(M\mid W_1,W_3,W_5,U,P,Z_2)\notag\\
 &\quad\stepeq{step:seq:common:e}{=}H(W_1,W_2,W_3,W_5\mid W_1,W_3,W_5,U,P,Z_2)\notag\\
 &\quad=H(W_2\mid W_1,W_3,W_5,U,P,Z_2)\stepeq{step:seq:common:f}{=}0,
 \label{eq:recover-M}
\end{align}
Step~\ref{step:seq:common:e} uses the fact that the contents of the four nodes and the file determine each other. Step~\ref{step:seq:common:f} follows from \eqn{repair-two}. We now apply Lemma~\ref{lem:sequential}. In step~\ref{step:seq:common:g}, we exchange $2$ and $3$ in the first entropy term by symmetry. This gives
\[
\begin{aligned}
 F-H(U,P)&=H(M)-H(U,P)=H(M\mid U,P)\\
 &\le H(W_1,W_3,Z_2)+H(W_5\mid W_1,W_2,U,R)\\
 &\stepeq{step:seq:common:g}{=}H(W_1,W_2,Z_3)+H(W_5\mid W_1,W_2,U,R).
\end{aligned}
\]
This inequality can be simplified to
\begin{align}
 F&\le H(U,P)+H(W_1,W_2,Z_3)+H(W_1,W_2,W_5,U,R)\notag\\
 &\quad-H(W_1,W_2,U,R)\notag\\
 &\stepeq{step:seq:common:h}{=}H(U,P)+H(W_1,W_2,Z_3)+H(W_1,W_2,W_5,R)\notag\\
 &\quad-H(W_1,W_2,U,R)\notag\\
 &=\cnt{sto}+\cnt{wwsax}+\cnt{wwwsxo}-\cnt{wwsxosyx},\label{eq:common-bound}
\end{align}
Step~\ref{step:seq:common:h} holds because $W_5$ determines $U$. By symmetry, exchanging $4$ and $5$ identifies the last entropy term with $\cnt{wwsxosyx}$.

\paragraph{First bound on file entropy}
\setcounter{stepcounter}{0}
\def\theHstepcounter{seq.first.\arabic{stepcounter}}
We start with
\begin{align}
 &H(W_2,W_5,V,R,P)\notag\\
 &\quad\stepeq{step:seq:first:a}{\le}H(W_2,W_5,V,P)+H(W_2,W_5,R)\notag\\
 &\qquad-H(W_2,W_5)\notag\\
 &\quad\stepeq{step:seq:first:b}{=}H(W_1,W_2,V,P)+H(W_1,W_2,V)\notag\\
 &\qquad-H(W_1,W_2).\label{eq:submod}
\end{align}
Step~\ref{step:seq:first:a} uses submodularity with the common variables $(W_2,W_5)$. For~\ref{step:seq:first:b}, exchange $1$ and $5$ in the first and last terms. In the middle term, use $(1,2,5)\mapsto(5,1,2)$ to send $R$ to $V$. We now combine \eqn{submod} with the preceding bounds.
\begingroup
\medmuskip=2.5mu
\thinmuskip=2mu
\begin{align}
 &F+\cnt{sot}+\cnt{sxyIwwzyo}\notag\\
 &=F+H(P,Q)+H(Q\mid W_1,W_2,V)\notag\\
 &=F+H(W_1,W_2,V,Q)+H(P,Q)-H(W_1,W_2,V)\notag\\
 &\stepeq{step:seq:first:c}{\le}H(U,P)+H(W_1,W_2,Z_3)+H(W_1,W_2,W_5,R)\notag\\
 &\quad+H(P,Q)-H(W_1,W_2,V)\notag\\
 &\stepeq{step:seq:first:d}{\le}H(U,P)+H(W_1,W_2,Z_3)+H(W_1)\notag\\
 &\quad+H(W_2,W_5,R,S_{1\to2},S_{1\to5})-H(S_{1\to2},S_{1\to5})\notag\\
 &\quad+H(P,Q)-H(W_1,W_2,V)\notag\\
 &\stepeq{step:seq:first:e}{=}H(U,P)+H(W_1,W_2,Z_3)+H(W_1)\notag\\
 &\quad+H(W_2,W_5,V,R,P)-H(W_1,W_2,V)\notag\\
 &\stepeq{step:seq:first:f}{\le}H(U,P)+H(W_1,W_2,Z_3)+H(W_1)\notag\\
 &\quad+H(W_1,W_2,V,P)-H(W_1,W_2)\notag\\
 &\stepeq{step:seq:first:g}{\le}H(U,P)+H(Z_3)+H(W_1)+H(W_1,W_2,V,P)\notag\\
 &\stepeq{step:seq:first:h}{\le}H(U,P)+H(Z_3)+H(W_1)+H(W_1)+3H(P)+H(Z_2)\notag\\
 &\stepeq{step:seq:first:i}{\le}2H(W_1)+5H(U)+2H(Z_3)\notag\\
 &=2\cnt{w}+5\cnt{s}+2\cnt{sao}.\label{eq:first-long}
\end{align}
\endgroup
In~\ref{step:seq:first:c}, the term $H(W_1,W_2,V,Q)$ cancels the negative term of \eqn{common-bound}. Step~\ref{step:seq:first:d} applies \eqn{node-three} with $(2,3,4,5)\mapsto(5,1,3,2)$. Step~\ref{step:seq:first:e} uses two separate relabelings. Mapping $(1,2,5)$ to $(4,2,3)$ gives $H(S_{1\to2},S_{1\to5})=H(P,Q)$. In the larger joint entropy, map $(1,2,3,4,5)$ to $(3,5,4,1,2)$. This exchanges the two stored nodes and sends $(R,S_{1\to2},S_{1\to5})$ to $(P,R,V)$. Step~\ref{step:seq:first:f} uses \eqn{submod}, and~\ref{step:seq:first:g} uses $H(Z_3\mid W_1,W_2)\le H(Z_3)$. In~\ref{step:seq:first:h}, exchange $4$ and $5$ in \eqn{budget-pair}. Finally,~\ref{step:seq:first:i} uses $H(U,P)\le H(U)+H(P)$ and symmetry.
Rewriting this inequality, we get
\begin{equation}\label{eq:first-estimate}
 F\le 2\cnt{w}+5\cnt{s}+2\cnt{sao}-\cnt{sot}-\cnt{sxyIwwzyo}.
\end{equation}
We will combine this inequality with a second bound on~$F$.

\paragraph{Second bound on file entropy}
\setcounter{stepcounter}{0}
\def\theHstepcounter{seq.second.\arabic{stepcounter}}
We start with
\begin{align}
 &H(W_1,W_5,P,V,R,Z_2)-H(T,U)\notag\\
 &\stepeq{step:seq:second:a}{=}H(W_1,W_5,P,V,R,T,U,Z_2)-H(T,U)\notag\\
 &=H(W_1,W_5,P,V,R,Z_2\mid T,U)\notag\\
 &\stepeq{step:seq:second:b}{=}H(W_1,W_5,P,V,R,Z_2\mid T,U)\notag\\
 &\quad+H(W_2\mid W_1,W_5,P,V,R,Z_2,T,U)\notag\\
 &=H(W_1,W_2,W_5,P,V,R,Z_2\mid T,U)\notag\\
 &=H(W_1,P,V,Z_2\mid T,U)\notag\\
 &\quad+H(W_2,W_5,R\mid W_1,P,V,Z_2,T,U)\notag\\
 &\stepeq{step:seq:second:c}{=}H(W_1,P,V,Z_2\mid T,U)\notag\\
 &\quad+H(W_2,W_5,R\mid W_1,W_2,P,V,Z_2,T,U)\notag\\
 &\stepeq{step:seq:second:d}{\le}H(W_1,P,V,Z_2\mid U)+H(W_5,R\mid W_1,W_2,T,U)\notag\\
 &=H(W_1,P,U,V,Z_2)-H(U)\notag\\
 &\quad+H(W_1,W_2,W_5,R,T,U)-H(W_1,W_2,T,U)\notag\\
 &\stepeq{step:seq:second:e}{=}H(W_1,P,U,V,Z_2)-H(U)\notag\\
 &\quad+H(W_1,W_2,W_5,R)-H(W_1,W_2,T,U),
 \label{eq:second-one}
\end{align}
where steps~\ref{step:seq:second:a} and~\ref{step:seq:second:e} follow from the fact that $(T,U)$ is determined by $W_5$. Step~\ref{step:seq:second:b} holds since $W_2$ can be repaired using $(W_1,W_5,V,P,Z_2)$. In~\ref{step:seq:second:c} we use the fact that $(W_1,U,V,P,Z_2)$ determines $W_2$. The inequality in~\ref{step:seq:second:d} holds since conditioning reduces entropy. Rewriting \eqn{second-one} in short form, we arrive at
\begin{equation}\label{eq:second-one-short}
 \cnt{wwsxosxyszysay}-\cnt{sot}\le \cnt{wsxyszyzuysay}-\cnt{s}+\cnt{wwwsxo}-\cnt{wwsxosxy}.
\end{equation}

Next, we write
\begin{align}
 &H(W_1,W_5,V,R,P,Q,Z_2)-H(W_2,W_5,R,Q)\notag\\
 &\stepeq{step:seq:second:f}{=}H(W_1,W_2,W_5,V,R,P,Q,Z_2)-H(W_2,W_5,R,Q)\notag\\
 &\stepeq{step:seq:second:g}{=}H(W_1,V,P,Z_2\mid W_2,W_5,U,R,Q)\notag\\
 &=H(P\mid W_2,W_5,U,R,Q)\notag\\
 &\quad+H(W_1,V,Z_2\mid W_2,W_5,U,R,P,Q)\notag\\
 &\stepeq{step:seq:second:h}{\le}H(P\mid W_2,W_5,Q)+H(W_1,V,Z_2\mid W_2,W_5,R,P)\notag\\
 &=H(W_2,W_5,P,Q)-H(W_2,W_5,Q)\notag\\
 &\quad+H(W_1,W_2,W_5,V,R,P,Z_2)-H(W_2,W_5,R,P)\notag\\
 &\stepeq{step:seq:second:i}{=}H(W_2,W_5,P,Q)-H(W_2,W_5,Q)\notag\\
 &\quad+H(W_1,W_5,V,R,P,Z_2)-H(W_2,W_5,R,P).
 \label{eq:second-two}
\end{align}
Here, the equalities in~\ref{step:seq:second:f} and~\ref{step:seq:second:i} hold since $W_2$ can be repaired from $(W_1,W_5,V,P,Z_2)$. Step~\ref{step:seq:second:g} holds since $U$ is a function of $W_5$. We remove some conditioning variables in~\ref{step:seq:second:h}. Simplifying this inequality in our shorthand notation, we get
\begin{equation}\label{eq:second-two-short}
 \cnt{wwsxosyxsyzszxsaz}+\cnt{wwsxy}+\cnt{wwsxosyt}\le \cnt{wwsxosyx}+\cnt{wwsxosxyszysay}+\cnt{wwsxosxy}.
\end{equation}

The tuple $(W_1,W_2,W_5,Q,Z_3)$ suffices to repair $W_3$. This, together with $k=4$, implies
\[
\begin{aligned}
 &H(M\mid W_1,W_2,W_5,Q,Z_3)\\
 &\qquad\le H(W_1,W_2,W_3,W_5\mid W_1,W_2,W_5,Q,Z_3)\\
 &\qquad=H(W_3\mid W_1,W_2,W_5,Q,Z_3)=0.
\end{aligned}
\]
Therefore, we can apply Lemma~\ref{lem:sequential} with
\begin{equation}\label{eq:second-arguments}
\begin{alignedat}{2}
 A&=R,&\quad B&=(W_1,Q,Z_2),\\
 K&=(W_2,W_5,U,V,P,Z_3),& L_1&=(W_2,W_5,Z_3),\\
 L_2&=(W_2,W_5,V,P,R),& X&=M.
\end{alignedat}
\end{equation}
We can write
\begin{align}
 &F-H(W_2,W_5,V,P,Z_3)\stepeq{step:seq:second:j}{=}H(M\mid W_2,W_5,V,P,Z_3)\notag\\
 &\stepeq{step:seq:second:k}{=}H(M\mid W_2,W_5,U,V,P,Z_3)\notag\\
 &\stepeq{step:seq:second:l}{\le}H(R\mid W_2,W_5,Z_3)+H(W_1,Q,Z_2\mid W_2,W_5,V,P,R)\notag\\
 &=H(W_2,W_5,R,Z_3)-H(W_2,W_5,Z_3)\notag\\
 &\quad+H(W_1,W_2,W_5,V,P,Q,R,Z_2)\notag\\
 &\quad-H(W_2,W_5,V,P,R)\notag\\
 &\stepeq{step:seq:second:m}{=}H(W_2,W_5,R,Z_3)-H(W_2,W_5,Z_3)\notag\\
 &\quad+H(W_1,W_5,V,P,Q,R,Z_2)\notag\\
 &\quad-H(W_2,W_5,V,P,R),\label{eq:second-three}
\end{align}
where step~\ref{step:seq:second:j} holds since all conditioning variables are functions of $M$. In~\ref{step:seq:second:k} we use the fact that $U$ is a function of $W_5$. In step~\ref{step:seq:second:l} we apply Lemma~\ref{lem:sequential} with $(A,B,K,L_1,L_2,X)$ defined in \eqn{second-arguments}, and~\ref{step:seq:second:m} holds since $W_2$ is a function of $(W_1,W_5,V,P,Z_2)$. This inequality can be rewritten as
\begin{equation}\label{eq:second-three-short}
 F\le \cnt{wwsxosyosax}+\cnt{wwsxosax}-\cnt{wwsax}+\cnt{wwsxosyxsyzszxsaz}-\cnt{wwsxosxtsyo}.
\end{equation}

Since any four nodes determine the file, we have
\begin{align}
 F&=H(W_1,W_2,W_3,W_5)\notag\\
 &\le H(W_1,W_2,W_3,W_5,V,P,Q,Z_2,Z_3)\notag\\
 &\stepeq{step:seq:second:n}{=}H(W_1,W_5,V,P,Q,Z_2,Z_3)\notag\\
 &\stepeq{step:seq:second:o}{\le}H(W_1,W_5,V)+H(P,Q)+H(Z_2,Z_3)\notag\\
 &=\cnt{wwsxy}+\cnt{sot}+\cnt{sat},\label{eq:second-four}
\end{align}
where~\ref{step:seq:second:n} follows from two successive repairs. Since $W_5$ determines $U$, the tuple $(W_1,V,P,W_5,Z_2)$ suffices to repair $W_2$. We then recover $W_3$ from $(W_1,W_2,Q,W_5,Z_3)$. Step~\ref{step:seq:second:o} uses subadditivity on $(W_1,W_5,V)$, $(P,Q)$, and $(Z_2,Z_3)$.

By symmetry, the following relabelings give equal entropies.
\begingroup
\small
\setlength{\jot}{3pt}
\begin{align*}
 (1,5)&\mapsto(5,1)\colon\\[-2pt]
 &H(W_2,W_5,V,P,Z_3)=H(W_1,W_2,V,P,Z_3),\\
 (1,5)&\mapsto(5,1)\colon\\[-2pt]
 &H(W_2,W_5,Z_3)=H(W_1,W_2,Z_3),\\
 (1,2,3,4)&\mapsto(4,1,2,3)\colon\\[-2pt]
 &H(W_2,W_5,Q)=H(W_1,W_5,V),\\
 (1,2,5)&\mapsto(5,1,2)\colon\\[-2pt]
 &H(W_2,W_5,R,Z_3)=H(W_1,W_2,V,Z_3),\\
 (1,3,4,5)&\mapsto(5,1,3,4)\colon\\[-2pt]
 &H(W_1,W_2,T,U)=H(W_2,W_5,P,Q),\\
 (3,4,5)&\mapsto(5,3,4)\colon\\[-2pt]
 &H(T,U)=H(P,Q),\\
 (1,2,5)&\mapsto(2,5,1)\colon\\[-2pt]
 &H(W_1,W_2,V,Q)=H(W_2,W_5,R,Q).
\end{align*}
\endgroup
Summing the inequalities in \eqn{common-bound}, \eqn{second-one-short}, \eqn{second-two-short}, \eqn{second-three-short}, and \eqn{second-four}, we get
\begin{equation}\label{eq:second-sum}
\begin{split}
 3F&\le \cnt{sto}-\cnt{s}+2\cnt{sot}+\cnt{sat}-\cnt{wwsxosyt}+2\cnt{wwwsxo}+\cnt{wwsxosax}\\
 &\quad+\cnt{wsxyszyzuysay}-\cnt{wwsxosxtsyo}+\cnt{wwsxosyosax}.
\end{split}
\end{equation}
To cancel $\cnt{wwsxosxtsyo}$ after applying \eqn{h14-bound} twice, we upper-bound the following entropy difference by removing $R$ from the conditioning set.
\begin{align}
 \cnt{wwsxosxtsyo}-\cnt{wwsxosyt}&=H(W_2,W_5,V,R,P)-H(W_2,W_5,R,P)\notag\\
 &=H(V\mid W_2,W_5,R,P)\notag\\
 &\le H(V\mid W_2,W_5,P)\notag\\
 &\stepeq{step:seq:second:p}{=}H(P\mid W_1,W_2,V)\notag\\
 &=H(W_1,W_2,P,V)-H(W_1,W_2,V)\notag\\
 &=\cnt{wwsto}-\cnt{wwsxo},\label{eq:difference}
\end{align}
where~\ref{step:seq:second:p} follows by symmetry under the permutation of the node indices $(2,3,4,5)\mapsto(2,4,3,1)$. We add two copies of \eqn{h14-bound} and one copy of \eqn{difference} to \eqn{second-sum} to obtain
\begin{equation}\label{eq:before-h20}
\begin{split}
 3F&\le \cnt{sto}-\cnt{s}+\cnt{sat}+2\cnt{w}-\cnt{wwsxo}+\cnt{wwsto}+\cnt{wwsxosax}\\
 &\quad+\cnt{wsxyszyzuysay}+\cnt{wwsxosyosax}\\
 &\stepeq{step:seq:second:q}{=}\cnt{sto}-\cnt{s}+\cnt{sat}+2\cnt{w}+\cnt{wwsto}\\
 &\quad+\cnt{wsxyszyzuysay}+\cnt{wwsxosyosax}+\cnt{saxIwwsxo},
\end{split}
\end{equation}
where~\ref{step:seq:second:q} holds since $\cnt{wwsxosax}-\cnt{wwsxo}=\cnt{saxIwwsxo}$.

We next derive two upper bounds on $\cnt{wwsxosyosax}$. For the first, we use the fact that conditioning cannot increase entropy to obtain
\begin{equation}\label{eq:h20-one}
\begin{split}
 \cnt{wwsxosyosax}&=H(W_1,W_2,V,P,Z_3)\\
 &=H(W_1,W_2,V,P)+H(Z_3\mid W_1,W_2,V,P)\\
 &\le H(W_1,W_2,V,P)+H(Z_3\mid W_1,W_2,V)\\
 &=\cnt{wwsto}+\cnt{saxIwwsxo}.
\end{split}
\end{equation}
For the second bound, we use exact repair of node $2$ to obtain
\begin{align}
 \cnt{wwsxosyosax}&=H(W_1,W_2,V,U,Z_3)\notag\\
 &\le H(W_1,W_2,V,U,P,Z_2,Z_3)\label{eq:h20-extra}\\
 &\stepeq{step:seq:second:r}{\le}H(W_1,V,U,P,Z_2,Z_3)\notag\\
 &=H(W_1,U,V,P,Z_2)+H(Z_3\mid W_1,U,V,P,Z_2)\notag\\
 &\le H(W_1,U,V,P,Z_2)+H(Z_3\mid Z_2)\notag\\
 &=H(W_1,U,V,P,Z_2)+H(Z_2,Z_3)-H(Z_2)\notag\\
 &=\cnt{wsxyszyzuysay}+\cnt{sat}-\cnt{sao},\label{eq:h20-two}
\end{align}
where we use \eqn{repair-two} in~\ref{step:seq:second:r}.

Next, we add \eqn{h20-one} and \eqn{h20-two} to twice the bound in \eqn{before-h20}. This leads to
\begin{align}
 6F&\le 2\cnt{sto}-2\cnt{s}-\cnt{sao}+3\cnt{sat}+4\cnt{w}+3\cnt{wwsto}+3\cnt{wsxyszyzuysay}+3\cnt{saxIwwsxo}\notag\\
 &\stepeq{step:seq:second:s}{\le}4\cnt{s}-\cnt{sto}-\cnt{sao}+3\cnt{sat}+4\cnt{w}+6\cnt{wsxyszyzuysay}+3\cnt{saxIwwsxo}\notag\\
 &\stepeq{step:seq:second:t}{\le}4\cnt{s}-\cnt{sto}-\cnt{sao}+3\cnt{sat}+4\cnt{w}\notag\\
 &\quad+6(\cnt{w}+\cnt{sto}+\cnt{s}+\cnt{sao})+3\cnt{saxIwwsxo}\notag\\
 &=10\cnt{s}+5\cnt{sto}+5\cnt{sao}+3\cnt{sat}+10\cnt{w}+3\cnt{saxIwwsxo},
 \label{eq:second-estimate}
\end{align}
In~\ref{step:seq:second:s}, apply \eqn{h9-bound} to each of the three copies of $\cnt{wwsto}$. In~\ref{step:seq:second:t}, group $U$ and $V$ together and use subadditivity to obtain $\cnt{wsxyszyzuysay}\le H(W_1)+H(U,V)+H(P)+H(Z_2)$.

\paragraph{Aggregating the additional helpers}
\setcounter{stepcounter}{0}
\def\theHstepcounter{seq.aggregate.\arabic{stepcounter}}
The negative terms in \eqn{first-estimate} concern one helper, whereas the corresponding positive terms in \eqn{second-estimate} concern all $t$ helpers in $Y$. We compare them before applying the storage and bandwidth budgets. Grouping the messages by sender and applying subadditivity, we obtain
\begin{equation}\label{eq:sum-pair}
\begin{split}
 \cnt{sat}&=H(S_{Y\to2},S_{Y\to3})\\
 &\le\sum_{y\in Y}H(S_{y\to2},S_{y\to3})=t\cdot \cnt{sot},
\end{split}
\end{equation}
where $t=|Y|$. Similarly, for the conditional entropies we have
\begin{equation}\label{eq:sum-cond}
\begin{split}
 \cnt{saxIwwsxo}&=H(S_{Y\to3}\mid W_1,W_2,S_{3\to2})\\
 &\le\sum_{y\in Y}H(S_{y\to3}\mid W_1,W_2,S_{3\to2})=t\cdot \cnt{sxyIwwzyo}.
\end{split}
\end{equation}
Now, combining \eqn{first-estimate} and \eqn{second-estimate} with coefficients $3t$ and $1$, respectively, we get
\begin{align*}
 &3(t+2)F\\
 &\le 3t[2\cnt{w}+5\cnt{s}+2\cnt{sao}-\cnt{sot}-\cnt{sxyIwwzyo}]\\
 &\quad+[10\cnt{s}+5\cnt{sto}+5\cnt{sao}+3\cnt{sat}+10\cnt{w}+3\cnt{saxIwwsxo}]\\
 &=(10+15t)\cnt{s}+5\cnt{sto}+(10+6t)\cnt{w}+(5+6t)\cnt{sao}\\
 &\quad+3[\cnt{sat}-t\cdot \cnt{sot}]+3[\cnt{saxIwwsxo}-t\cdot \cnt{sxyIwwzyo}]\\
 &\stepeq{step:seq:aggregate:a}{\le}(10+15t)\cnt{s}+5\cnt{sto}+(10+6t)\cnt{w}+(5+6t)\cnt{sao}\\
 &\stepeq{step:seq:aggregate:b}{\le}(10+15t)\beta+5(2\beta)+(10+6t)\alpha+(5+6t)(t\beta)\\
 &=(10+6t)\alpha+(20+20t+6t^2)\beta,
\end{align*}
where~\ref{step:seq:aggregate:a} follows from \eqn{sum-pair} and \eqn{sum-cond}, and in~\ref{step:seq:aggregate:b} we use $\cnt{s}=H(S_{1\to2})\le\beta$, $\cnt{sto}=H(S_{1\to3},S_{2\to3})\le H(S_{1\to3})+H(S_{2\to3})\le 2\beta$, $\cnt{w}=H(W_1)\le\alpha$, and $\cnt{sao}=H(S_{Y\to2})\le\sum_{y\in Y}H(S_{y\to2})\le t\cdot\beta$.
Substituting $t=d-4$ gives \eqn{first}. When $d=4$, the coefficient $3t$ vanishes and the second estimate alone suffices.
\end{proof}

\section{Optimality of the facet between modes 2 and 3: Conditional copies}\label{app:it}
We prove \eqn{second} by tracking $\cnt{sot}=H(P,Q)$, the joint entropy of two messages from helper $4$. The first bound on $F$ contains $s\cnt{sot}$. For the second, we lower-bound $I(P;Q)=2\cnt{s}-\cnt{sot}$ by adapting Tian's conditional-copy construction \cite[Sec.~4.2, Lemma~2]{Tian26b}. This gives a term $-\cnt{sot}$ that lets us eliminate the joint entropy.

\begin{proof}[Proof of \eqn{second}]
As in Section~\ref{sec:sym}, restrict to $d+1$ nodes and assume symmetry. We use Table~\ref{tab:entropy} and extend the notation in \eqn{de:vars} to include $Z_4$. In particular,
\begin{align*}
 U&=S_{5\to2},  \qquad\quad V=S_{3\to2}, \qquad \quad T=S_{5\to4},\\
 P&=S_{4\to2},  \qquad\quad Q=S_{4\to3} ,\\
 Z_i&=S_{Y\to i}= S_{[6:d+1]\to i},\qquad i=2,3,4.
\end{align*}
We also define
\begin{align*}
 L_i=S_{[5:d+1]\to i}=(S_{5\to i},Z_i),\qquad i=2,3,4.
\end{align*}
Thus, $L_2=(U,Z_2)$, $L_3=(S_{5\to3},Z_3)$, and $L_4=(T,Z_4)$. When $d=4$, $Z_i$ is constant and $L_i$ consists of the single message $S_{5\to i}$.

\paragraph{First bound on the file size}
\setcounter{stepcounter}{0}
\def\theHstepcounter{middle.4.\arabic{stepcounter}}
Given $(W_1,W_4,V,L_2,L_3)$, first compute the messages from nodes $1$ and $4$ to node $2$. Together with $V$ and $L_2$, these repair $W_2$. Now $W_1,W_2,W_4$ determine the three messages that, together with $L_3$, repair $W_3$. The contents of these four nodes determine $M$. Thus,
\begin{align}
 F&\stepeq{step:it-file}{=}H(W_1,W_4,V,L_2,L_3)\notag\\
 &\stepeq{step:it-group}{\le} H(W_1,W_4)+H(V)+\sum_{p\in [5:d+1]}H(S_{p\to2},S_{p\to3})\notag\\
 &\stepeq{step:it-table}{=}\cnt{ww}+\cnt{s}+s \cnt{sot}.
 \label{eq:it-first}
\end{align}
Step~\ref{step:it-file} uses the recovery argument above and the fact that the file determines all five variables. In~\ref{step:it-group}, we group the messages in $(L_2,L_3)$ by sender before applying subadditivity. In~\ref{step:it-table}, each of the $s$ pairs has entropy $\cnt{sot}$ by symmetry.

\paragraph{Two bounds from exact repair}
\setcounter{stepcounter}{0}
\def\theHstepcounter{middle.5.\arabic{stepcounter}}
We can write
\begin{align}
 I(W_4;W_1,W_2,W_3)&=H(W_4)-H(W_4\mid W_1,W_2,W_3)\notag\\
 &\stepeq{step:it-repair}{\ge}H(W_4)-H(L_4\mid W_1,W_2,W_3)\notag\\
 &\geq H(W_4)-H(L_4)\notag\\
 &\stepeq{step:it-sum}{\ge}\cnt{w}-s \cnt{s},
 \label{eq:it-repair-i}
\end{align}
where~\ref{step:it-repair} follows from exact repair, and step~\ref{step:it-sum} follows from $H(L_4)\le \sum_{p\in[5:d+1]}H(S_{p\to4})$.

For the repair of node $2$, we next bound the information about $W_4$ that remains after observing $P=S_{4\to2}$. We have
\begin{align}
 I&(W_4;W_1,W_2,W_3,L_2\mid P)\notag\\
 &=H(W_1,W_2,W_3,L_2\mid P)-H(W_1,W_2,W_3,L_2\mid W_4,P)\notag\\
 & \stepeq{step:it-drop}{=}H(W_1,W_3,L_2\mid P)-H(W_1,W_2,W_3,L_2\mid W_4)\notag\\
 &\stepeq{step:it-recover}{\leq} H(W_1,W_3) + H(L_2)-H(W_1,W_2,W_3,W_4) + H(W_4)\notag\\
 & \stepeq{step:it-slack}{\le}\cnt{ww}+s \cnt{s}-F+\cnt{w}.
 \label{eq:it-repair-a}
\end{align}
In~\ref{step:it-drop}, $(W_1,W_3,P,L_2)$ repairs $W_2$, and $W_4$ determines $P$. In~\ref{step:it-recover}, subadditivity bounds the first entropy. The second equals $F-H(W_4)$ because the four nodes recover $M$ and $M$ determines $L_2$. Step~\ref{step:it-slack} uses $H(W_1,W_3)=\cnt{ww}$ and $H(L_2)\le s \cnt{s}$.

Exchanging nodes $2$ and $3$ replaces $(P,L_2)$ by $(Q,L_3)$. Thus \eqn{it-repair-a} gives
\begin{align}
 I(W_4;W_1,&W_2,W_3,L_i\mid S_{4\to i})
 \le \cnt{w}+\cnt{ww}+s \cnt{s}-F,
 \label{eq:it-two-repairs}
\end{align}
for $i=2,3$.

\paragraph{A lower bound on the information shared by $P$ and $Q$}
\setcounter{stepcounter}{0}
\def\theHstepcounter{middle.6.\arabic{stepcounter}}
We seek a second upper bound on $F$ in which $\cnt{sot}$ has a negative coefficient. Since $I(P;Q)=2\cnt{s}-\cnt{sot}$, we first derive a lower bound on $I(P;Q)$. For any auxiliary random variable $X$, we have
\begin{align}
    &I(W_4;X)-I(W_4;X\mid P)-I(W_4;X\mid Q)\notag\\
 &\quad\stepeq{step:it-chain}{=} I(P;X)+I(Q;X)-I(W_4;X)\notag\\
 &\quad\stepeq{step:it-pair}{=} I(P;Q)-I(P;Q\mid X)-I(W_4;X\mid P,Q)\notag\\
 &\quad\stepeq{step:it-nonneg}{\le}2\cnt{s}-\cnt{sot}.
 \label{eq:it-pair}
\end{align}
For~\ref{step:it-chain}, use $I(W_4;X)=I(P;X)+I(W_4;X\mid P)$ and the analogous identity for $Q$. For~\ref{step:it-pair}, expand $I(W_4;X)$ by first revealing $(P,Q)$, both functions of $W_4$, and use
\[
 I(P;X)+I(Q;X)-I(P,Q;X)=I(P;Q)-I(P;Q\mid X).
\]
Step~\ref{step:it-nonneg} drops two nonnegative conditional mutual information terms.

Set $X=(W_1,W_2,W_3,C)$. We specify the auxiliary tuple $C$ below. We bound each term on the left-hand side of~\eqref{eq:it-pair}. We have
\begin{align}
 I(W_4;X)&=H(W_4)-H(W_4\mid W_1,W_2,W_3,C)\notag\\
 &\geq H(W_4)-H(W_4,L_4\mid W_1,W_2,W_3,C)\notag\\
 &= H(W_4)-H(L_4\mid W_1,W_2,W_3,C) \notag\\
 &\quad - H(W_4\mid W_1,W_2,W_3,L_4,C)\notag\\
 &\stepeq{step:it-gain}{=}  H(W_4)-H(L_4\mid W_1,W_2,W_3,C)\notag\\
 &\geq  \cnt{w}-H(L_4\mid C),
 \label{eq:it-gain}
\end{align}
where~\ref{step:it-gain} holds because $(W_1,W_2,W_3)$ and $L_4$ together determine all the messages needed to repair $W_4$.

We can also write
\begin{align}
 &I(W_4;X\mid S_{4\to i})\notag\\
 &\quad\stepeq{step:it-adjoin}{\le} I(W_4;W_1,W_2,W_3,L_i,C\mid S_{4\to i})\notag\\
 &\quad=I(W_4;W_1,W_2,W_3,L_i\mid S_{4\to i})\notag\\
 &\quad \quad +I(W_4;C\mid W_1,W_2,W_3,L_i,S_{4\to i})\notag\\
 &\quad\stepeq{step:it-file-cond}{\le}\cnt{w}+\cnt{ww}+s \cnt{s}-F
 +H(C\mid W_1,W_2,W_3,L_i,S_{4\to i})\notag\\
 &\quad \quad -H(C\mid W_1,W_2,W_3,W_4, L_i,S_{4\to i})\notag\\
 &\quad\stepeq{step:it-file-cond:2}{\le}\cnt{w}+\cnt{ww}+s \cnt{s}-F
 +H(C\mid L_i) -H(C\mid M, L_i)\notag\\
 &\quad =\cnt{w}+\cnt{ww}+s \cnt{s}-F +I(M;C\mid L_i).
 \label{eq:it-loss}
\end{align}
Step~\ref{step:it-adjoin} adjoins $L_i$ to $X$. We apply \eqn{it-two-repairs} in~\ref{step:it-file-cond}. In~\ref{step:it-file-cond:2}, we retain only $L_i$ in the first conditioning set. In the second, the four stored variables determine $M$ and $M$ determines every repair message. The two choices $i=2,3$ give the two penalties in \eqn{it-pair}.

Substituting \eqn{it-gain} and \eqn{it-loss} for $i=2$ and $i=3$ into \eqn{it-pair}, we get
\begin{align}
2\cnt{s}-\cnt{sot}\ge{}& \cnt{w}-2 [\cnt{w}+\cnt{ww}+s \cnt{s}-F]\label{eq:it-three}\\
 &-H(L_4\mid C)-I(M;C\mid L_2)-I(M;C\mid L_3).\notag
\end{align}
\paragraph{Choosing the auxiliary variables}
\setcounter{stepcounter}{0}
\def\theHstepcounter{middle.7.\arabic{stepcounter}}
We want $C$ to reduce $H(L_4\mid C)$ while keeping both penalties $I(M;C\mid L_i)$ small. We follow the product sampling rule in Tian \cite[eq.~(13)]{Tian26b}. For each helper $p\in[5:d+1]$, draw a conditional copy
\begin{align*}
 C_p=\big(\widetilde{W}_2^{(p)},\widetilde{W}_3^{(p)},\widetilde{W}_4^{(p)}\big)
\end{align*}
of $(W_2,W_3,W_4)$ given $W_p$. The superscript identifies the helper. We sample all three components jointly from the conditional distribution of $(W_2,W_3,W_4)$ given $W_p$.
Define $C:=(C_p:p\in[5:d+1])$. Given $M=m$, we draw the triples independently across helpers according to
\begin{align}
 &\Pr(C=c\mid M=m)\notag\\
 &\quad=\prod_{p\in[5:d+1]}
 \Pr((W_2,W_3,W_4)=c_p\mid W_p=W_p(m)),
 \label{eq:it-product}
\end{align}
where $c=(c_p:p\in[5:d+1])$, each $c_p$ is a triple, and $W_p(m)$ denotes the contents of node $p$ when the file is $m$. This construction leaves the joint distribution of the original variables unchanged. For each $p$, the conditional law of $C_p$ given $M$ depends on $M$ only through $W_p$. Averaging over the files with $W_p=w$ gives
\begin{align}
 &\Pr(C_p=c_p\mid W_p=w)\notag\\
 &\quad=\Pr((W_2,W_3,W_4)=c_p\mid W_p=w).
 \label{eq:it-copy}
\end{align}
Thus $(W_p,C_p)$ and $(W_p,W_2,W_3,W_4)$ have the same distribution. This remains true when we append any messages sent by $p$ to both tuples, since those messages are functions of $W_p$.

For every $p\in[5:d+1]$, we have
\begin{align}
 I(W_p;C_p)&\stepeq{step:it-copy}{=}I(W_p;W_2,W_3,W_4)\notag\\
 &\stepeq{step:it-copy-gain}{=}I(W_4;W_1,W_2,W_3)\notag\\
 &\stepeq{step:eq:it-repair-i}{\ge} \cnt{w}-s \cnt{s},
 \label{eq:it-copy-gain}
\end{align}
Step~\ref{step:it-copy} uses \eqn{it-copy}. For~\ref{step:it-copy-gain}, apply the permutation $(1,2,3,4,p)\mapsto(p,1,2,3,4)$. Step~\ref{step:eq:it-repair-i} follows from \eqn{it-repair-i}. For the conditional bound below, fix $p\in[5:d+1]$ and $i\in\{2,3,4\}$. Then
\begin{align}
 I(W_p;C_p\mid S_{p\to i})
 &\stepeq{step:it-copy:2}{=} I(W_p;W_2,W_3,W_4\mid S_{p\to i})\notag\\
 &\stepeq{step:it-copy-loss}{=} I(W_4;W_1,W_2,W_3\mid P)\notag\\
 &\leq I(W_4;W_1,W_2,W_3,L_2\mid P)\notag\\
 &\stepeq{step:eq:it-two-repairs:2}{\le}\cnt{w}+\cnt{ww}+s\cnt{s}-F.
 \label{eq:it-copy-loss}
\end{align}
Step~\ref{step:it-copy:2} uses \eqn{it-copy}. In~\ref{step:it-copy-loss}, relabel helper $p$ as $4$, receiver $i$ as $2$, and the two remaining nodes in $\{2,3,4\}$ as $1$ and $3$. This maps $S_{p\to i}$ to $P$ even when $i=4$. We then adjoin $L_2$ and apply \eqn{it-two-repairs} in~\ref{step:eq:it-two-repairs:2}.

\paragraph{Bounding the three terms in \eqn{it-three}}
\setcounter{stepcounter}{0}
\def\theHstepcounter{middle.8.\arabic{stepcounter}}
For each helper $p\in [5:d+1]$, the message sent to node $4$ satisfies
\begin{align}
 I(S_{p\to4};C_p)
 &\stepeq{step:it-message}{=}I(W_p;C_p)-I(W_p;C_p\mid S_{p\to4})\notag\\
 &\stepeq{step:it-copy-bounds}{\ge} [\cnt{w}-s \cnt{s}]-[\cnt{w}+\cnt{ww}+s \cnt{s}-F],\label{eq:Ip_Cp}
\end{align}
where~\ref{step:it-message} follows by expanding $I(W_p,S_{p\to4};C_p)$ in two ways and using $H(S_{p\to4}\mid W_p)=0$, and step~\ref{step:it-copy-bounds} uses \eqn{it-copy-gain} and \eqn{it-copy-loss} with $i=4$. Consequently,

\begin{align}
 H(L_4\mid C)
 &=H(S_{5\to4},\ldots,S_{d+1\to4}\mid C)\notag\\
 &\le\sum_{p\in [5:d+1]}H(S_{p\to4}\mid C)\notag\\
 &\stepeq{step:it-copy:3}{\le}\sum_{p\in [5:d+1]}H(S_{p\to4}\mid C_p)\notag\\
 &\stepeq{step:it-cond-drop}{=}\sum_{p\in[5:d+1]}\big[H(S_{p\to4})-I(S_{p\to4};C_p)\big]\notag\\
 &\stepeq{step:eq:Ip_Cp}{\le} s\big[(2s+1)\cnt{s}+\cnt{ww} -F\big].
 \label{eq:it-aggregate-h}
\end{align}
Conditional subadditivity first separates the incoming messages while retaining all of $C$. In~\ref{step:it-copy:3}, keeping only the matching triple cannot decrease any of the entropies. For example,
\[
 H(S_{5\to4}\mid C)\le H(S_{5\to4}\mid C_5).
\]
This step does not require independence. Step~\ref{step:it-cond-drop} uses the definition of mutual information, and~\ref{step:eq:Ip_Cp} applies \eqn{Ip_Cp} to each of the $s$ helpers.

Next, for $i=2,3$, we have
\begin{align}
    H(C\mid L_i) &= H(C_5,C_6,\dots, C_{d+1}\mid L_i)\notag\\
    &\leq \sum_{p\in [5:d+1]} H(C_p \mid L_i)\notag\\
 &\stepeq{step:it-aggregate-c}{\le}\sum_{p\in [5:d+1]}H(C_p\mid S_{p\to i}),\label{eq:it-aggregate-i:1}
\end{align}
In~\ref{step:it-aggregate-c}, the term for helper $p$ retains only $S_{p\to i}$ from $L_i$. For the entropy conditioned on the file, we have
\begin{align}
 H(C\mid M,L_i)
 &\stepeq{step:it-deterministic}{=}  H(C\mid M)\notag\\
 &= H(C_5,C_6,\dots, C_{d+1} \mid M)\notag\\
 &\stepeq{step:eq:it-product}{=}\sum_{p\in [5:d+1]}H(C_p\mid M)\notag\\
 &\stepeq{step:eq:it-product:2}{=}\sum_{p\in [5:d+1]}H(C_p\mid W_p).\label{eq:it-aggregate-i:2}
\end{align}
Since $M$ determines $L_i$, step~\ref{step:it-deterministic} holds even though $M$ need not determine $C$. As in Tian's derivation of \cite[eq.~(15)]{Tian26b}, the sign of the entropy term matters. We need an upper bound on $H(C\mid L_i)$ but subtract $H(C\mid M)$. Subadditivity alone would bound this second entropy in the wrong direction. The product law \eqn{it-product} gives equality in~\ref{step:eq:it-product} by conditional independence. Step~\ref{step:eq:it-product:2} uses the fact that the law of $C_p$ given the file depends only on $W_p$.

Subtracting~\eqref{eq:it-aggregate-i:2} from~\eqref{eq:it-aggregate-i:1}, we get
\begin{align}
 I(M;C\mid L_i) &= H(C\mid L_i) - H(C\mid M, L_i)\notag\\
 &\le\sum_{p\in [5:d+1]}\big[H(C_p\mid S_{p\to i})
                    -H(C_p\mid W_p)\big]\notag\\
 &\stepeq{step:it-outgoing}{=}\sum_{p\in[5:d+1] }I(W_p;C_p\mid S_{p\to i})\notag\\
 &\stepeq{step:it-copy-loss:1}{\le} s[\cnt{w}+\cnt{ww}+s \cnt{s}-F].
 \label{eq:it-aggregate-i}
\end{align}
Here, in~\ref{step:it-outgoing}, we use $H(C_p\mid W_p)=H(C_p\mid W_p,S_{p\to i})$, and~\ref{step:it-copy-loss:1} follows from~\eqn{it-copy-loss}.

\paragraph{Second bound on the file size}
\setcounter{stepcounter}{0}
\def\theHstepcounter{middle.9.\arabic{stepcounter}}
Substituting \eqn{it-aggregate-h} and the two instances of \eqn{it-aggregate-i} for $i=2,3$ into \eqn{it-three} gives
\begin{align*}
 2\cnt{s}-\cnt{sot} &\ge 2F-\cnt{w}- 2\cnt{ww} -2s\cnt{s}\notag\\
 &\quad -s[(2s+1)\cnt{s} + \cnt{ww} -F] \notag\\
 &\quad -2s[\cnt{w}+\cnt{ww}+s \cnt{s}-F],
\end{align*}
or equivalently,
\begin{align}
 (3s+2)F\le{}&(2s+1)\cnt{w}+(3s+2)\cnt{ww}\notag\\
 &+(4s^2+3s+2)\cnt{s}-\cnt{sot}.
 \label{eq:it-second}
\end{align}

\paragraph{Combining the two bounds}
\setcounter{stepcounter}{0}
\def\theHstepcounter{middle.10.\arabic{stepcounter}}
The coefficient of $\cnt{sot}$ is $s$ in \eqn{it-first} and $-1$ in \eqn{it-second}. Adding $s$ times \eqn{it-second} to \eqn{it-first} therefore eliminates $\cnt{sot}$ and gives
\begin{align}
    &(3s^2+2s+1)F \notag\\
    &\leq s(2s+1)\cnt{w}+s(3s+2)\cnt{ww}+s(4s^2+3s+2)\cnt{s}\notag\\
 &\quad  +\cnt{ww} + \cnt{s}\notag\\
 &=(2s^2+s) \cnt{w} + (4s^3+3s^2+2s+1) \cnt{s}  \notag\\
 &\qquad +(3s^2+2s+1)\cnt{ww}\notag\\
 &\stepeq{step:it-budgets}{\leq} (2s^2+s) \cnt{w} + (4s^3+3s^2+2s+1) \cnt{s} \notag\\
 &\qquad+ 2(3s^2+2s+1)\cnt{w}\notag\\
 &= (8s^2+5s+2) \cnt{w} + (4s^3+3s^2+2s+1) \cnt{s}\notag\\
 &\stepeq{step:eval}{\leq} (8s^2+5s+2) \alpha + (4s^3+3s^2+2s+1) \beta.
 \label{eq:thm-middle:2}
\end{align}
Step~\ref{step:it-budgets} follows from subadditivity and symmetry, since
\[\cnt{ww} = H(W_1,W_2)\leq H(W_1)+H(W_2) = 2\cnt{w}.\]
In~\ref{step:eval}, we use the budgets $\cnt{w}=H(W_1)\le\alpha$ and $\cnt{s}=H(S_{1\to2})\le\beta$. Substituting $s=d-3$ into \eqn{thm-middle:2} gives \eqn{second}.
\end{proof}

\section*{AI Assistance Disclosure}
The author formulated the problem and directed the investigation. Claude Opus 5.5, accessed through Claude Code, assisted with the literature review, entropy programs, and drafting. OpenAI Codex assisted with the sequential-recovery and conditional-copy arguments, checks of the supporting inequalities and references, and manuscript preparation. The author used ChatGPT Astra 6.3 for writing and editing and OpenAI tools to simplify several proofs.

\bibliographystyle{IEEEtran}
\bibliography{main}

\end{document}